\PassOptionsToPackage{hyperfootnotes=false}{hyperref}
\documentclass{aastex701}
\usepackage{graphicx}
\usepackage{amsmath}
\usepackage{xcolor}
\journalinfo{Accepted for publication in The Astrophysical Journal on 2026 December 16}

\begin{document}

\title{Spatial Offsets between X-ray and TeV Emission from a Single Pulsar-Injected Electron Population in Magnetic-Mirage Halos}

\author[0009-0000-5615-7769]{Jiaxu Sun}
\email{602025260008@smail.nju.edu.cn}
\affiliation{School of Astronomy \& Space Science, Nanjing University, 163 Xianlin Avenue, Nanjing 210023, China}

\author[0000-0001-8918-5248]{Yiwei Bao}
\email{sjtu0538015@sjtu.edu.cn}
\affiliation{State Key Laboratory of Dark Matter Physics, Tsung-Dao Lee Institute \& School of Physics and Astronomy, Shanghai Jiao Tong University, Shanghai 201210, China}

\author[0000-0002-4753-2798]{Yang Chen}
\email{ygchen@nju.edu.cn}
\affiliation{School of Astronomy \& Space Science, Nanjing University, 163 Xianlin Avenue, Nanjing 210023, China}
\affiliation{Key Laboratory of Modern Astronomy and Astrophysics, Nanjing University, Ministry of Education, Nanjing 210023, China}

\correspondingauthor{Yiwei Bao} 
\email{sjtu0538015@sjtu.edu.cn}
\correspondingauthor{Yang Chen}
\email{ygchen@nju.edu.cn}

\begin{abstract}
\begingroup
Spatially offset or multipeaked gamma-ray emission can complicate the association of an extended source with a nearby pulsar.
Building on the magnetic-mirage framework for anisotropic transport and projection,
we test whether a single pulsar-injected electron population can produce displaced X-ray synchrotron and TeV inverse-Compton morphologies.
We follow electron trajectories through three-dimensional turbulent magnetic fields and construct paired emission maps for a finite-duration episode of hemispheric injection.
The two bands weight the electron-energy distribution differently, and the synchrotron brightness also depends on the local transverse magnetic field.
In one field realization and viewing direction, the brightness maxima are about 16 pc apart, while the full-map centroids differ by about 2 pc.
Equal apertures centered on the two maxima exchange their brightness ranking between bands.
Across three field realizations, we find examples with more X-ray peaks than TeV peaks and others with more TeV peaks than X-ray peaks.
Distinct bright regions in the two bands can thus share an accelerator, making an association based on peak positions alone ambiguous.
\par\endgroup
\end{abstract}

\section{Introduction}
\label{sec:intro}

Extended TeV emission around middle-aged pulsars probes how relativistic electron--positron pairs escape from pulsar wind nebulae (PWNe)
and propagate through the surrounding interstellar medium.
Within isotropic diffusion models,
the degree-scale halos around Geminga and Monogem imply effective diffusion coefficients near these pulsars
substantially below the Galactic-average value inferred from cosmic-ray data
\citep{Abeysekara2017, HAWCGemingaMonogem2024}.
A recent stacking analysis with the High-Altitude Water Cherenkov (HAWC) Observatory further suggests that extended TeV halos may be common around isolated middle-aged pulsars
\citep{HAWCStacking2025}.
Meanwhile,
surveys by the High Energy Stereoscopic System (H.E.S.S.),
HAWC,
and the Large High Altitude Air Shower Observatory (LHAASO)
have revealed many extended or unidentified Galactic gamma-ray sources whose physical associations remain uncertain
\citep{Abdalla2018HGPS, Albert2020, Cao2024LHAASO}.
Yet positional coincidence and TeV morphology alone may not uniquely identify the responsible accelerator.

The relative positions of the pulsar,
the X-ray emission,
and the TeV emission can help constrain the physical origin of complex source morphology.
Spatial offsets in evolved pulsar systems can arise from pulsar motion
or asymmetric interaction of a PWN with the reverse shock of its parent supernova remnant (SNR)
\citep{VanDerSwaluw2004, Blondin2001}.
Anisotropic particle transport and projection in turbulent magnetic fields
provide another route to apparent offsets.
In the magnetic-mirage scenario,
filamentary electron propagation can make emission powered by one pulsar appear as multiple TeV sources
and can produce large apparent pulsar--TeV offsets
\citep{Bao2025PRL, Bao2025PRD}.
The brightest TeV region therefore need not coincide with either the present pulsar position
or the brightest X-ray synchrotron region.
The connected 1LHAASO J0206+4302u,
J0212+4254u,
and J0216+4237u region provides a concrete example of this ambiguity.
Under homogeneous isotropic diffusion,
a single traveling-PWN interpretation of this dumbbell-like morphology requires a diffusion coefficient well below the Bohm limit
\citep{LHAASODumbbell2025}.

The same high-energy electron population that produces TeV inverse-Compton emission
can also produce synchrotron X-rays in the ambient magnetic field
\citep{Liu2019XrayGeminga, GemingaXray2024}.
However,
the two signals weight that population differently.

In the low-field regime relevant to the present calculation,
1--10 keV synchrotron emission samples the highest-energy end of the electron distribution
and depends on the local perpendicular magnetic field \(B_\perp\)
\citep{Blumenthal1970, RybickiLightman1979}.
Here \(B_\perp\) is the magnetic-field component perpendicular to the instantaneous electron velocity.
Relativistic beaming also makes the observed synchrotron emission sensitive to viewing direction
and local magnetic-field geometry
\citep{RybickiLightman1979, YangZhang2018}.

The two bands therefore need not trace the same projected morphology.
Under such low-field conditions,
the diffuse X-ray counterpart may also be faint
and sensitive to the high-energy extent of the electron spectrum
\citep{GemingaXray2024}.

\begingroup
We calculate individual electron trajectories in three-dimensional magnetic fields
containing regular and turbulent components
and construct paired 1--10 keV synchrotron and 1--500 TeV inverse-Compton maps.
We ask whether anisotropic transport, magnetic geometry and viewing direction can make different regions of this single electron population dominate the two bands and appear as distinct sources.
\par\endgroup

Section~\ref{sec:methods} describes the transport calculation and the morphology measures.
Section~\ref{sec:results} presents the projected maps, and Section~\ref{sec:discussion} discusses their implications for source associations.

\section{Model and Methods}
\label{sec:methods}

\subsection{Magnetic-field Construction and Particle Transport}
\label{subsec:transport}

Following the magnetic-mirage trajectory calculations of \citet{Bao2025PRD},
we calculate individual electron trajectories in prescribed multiscale turbulent magnetic fields.
The turbulent component is represented by the superposition of four periodic grid fields,
following the nested-grid strategy of \citet{Giacinti2012NestedGrid}
and its application to TeV-halo electron propagation by \citet{LopezCoto2018}.

\begingroup
The field generator samples transverse Fourier modes with amplitudes proportional to $|\boldsymbol k|^{-11/6}$ for integer mode indices $2.56<|\boldsymbol k|\leq128$.
\par\endgroup

Each level follows a Kolmogorov-like turbulent power spectrum
\citep{Kolmogorov1941}
and is normalized independently on its native grid to an rms amplitude \(b_j\),
with
\(\sum_j b_j^2=1\).
The grid scales,
relative amplitudes,
and other numerical parameters are listed in Appendix~\ref{app:numerical_parameters}.

The total magnetic field is
\begin{equation}
\boldsymbol{B}(\boldsymbol{x})
=
B_{\rm reg}\hat{\boldsymbol{x}}
+
\sigma_B
\sum_{j=1}^{4}
\mathcal{I}_j
\left[\boldsymbol{G}_j\right](\boldsymbol{x}),
\label{eq:magnetic_field}
\end{equation}
where \(B_{\rm reg}\) is the strength of the uniform regular field,
which is directed along \(+x\),
and \(\boldsymbol{G}_j\) is the turbulent field on grid level \(j\).
The operator \(\mathcal{I}_j\) denotes periodic trilinear interpolation
from level \(j\) to the particle position.

We adopt
\(B_{\rm reg}=1~\mu\mathrm{G}\)
and
\(\sigma_B=1~\mu\mathrm{G}\).
The interpolated grid fields are not renormalized after summation.
Accordingly,
\(\sigma_B\) specifies the nominal turbulent-field normalization
rather than the exact spatial rms of each finite realization.

\begingroup
The prescribed field is static and receives no feedback from the electrons.
Appendix~\ref{app:sensitivity} gives matched tests of field amplitude, source motion, and injection direction.
\par\endgroup

Electrons are injected at the fixed source position
\(\boldsymbol{x}_0=(0,0,0)\) at a constant rate over a 300 yr interval
and propagated through the prescribed magnetic field.
Initial velocity directions are sampled uniformly over the hemisphere \(v_x\geq0\),
with speed \(c\). The hemisphere is aligned with the regular field and represents
one-sided escape. Section~\ref{subsec:limitations} and Appendix~\ref{app:sensitivity}
discuss the implications of these assumptions.

\begingroup
The orbits use a time-centered drift--rotation--drift update with an exact frozen-field rotation and split radiative losses \citep{Boris1970,Zenitani2018}.
\par\endgroup

The injected differential electron spectrum is

\begin{equation}
\frac{dN_{\rm inj}}{dE}
\propto
E^{-\alpha}
\exp\left(
-\frac{E}{E_{\rm cut}}
\right),
\qquad
E_{\min}\leq E\leq E_{\max},
\label{eq:injection_spectrum}
\end{equation}

with
\(\alpha=2.0\),
\(E_{\rm cut}=1~\mathrm{PeV}\),
\(E_{\min}=17.57~\mathrm{TeV}\),
and
\begingroup
\(E_{\max}=10^4~\mathrm{TeV}\) in the reference X-ray--TeV maps.
The total injected energy is \(10^{47}\) erg over the adopted energy range
and release interval, before source-specific flux normalization. The GeV
calculation extends \(E_{\min}\) to 0.01~TeV. Sampling parameters appear
in Appendix~\ref{app:numerical_parameters}.
\par\endgroup

\subsection{Radiative Losses and Observer-dependent Emissivity}
\label{subsec:radiation}

Synchrotron and inverse-Compton losses are applied continuously along each particle trajectory.
The electron energy evolves according to

\begin{equation}
\frac{dE}{dt}
=
-P_{\rm syn}
-
P_{\rm IC},
\label{eq:radiative_losses}
\end{equation}

where \(P_{\rm syn}\) and \(P_{\rm IC}\) are the synchrotron and inverse-Compton powers,
respectively.

The synchrotron energy-loss calculation uses the component of the local magnetic field perpendicular to the instantaneous particle velocity,

\begin{equation}
B_\perp
=
\frac{
\left|
\boldsymbol{v}\times\boldsymbol{B}
\right|
}{v}.
\label{eq:bperp}
\end{equation}

We apply the fixed-pitch-angle ultrarelativistic synchrotron power along each trajectory,
\begin{equation}
P_{\rm syn}
=\frac{\sigma_T c}{4\pi}B_\perp^2\gamma^2,
\qquad \gamma=\frac{E}{m_ec^2},
\label{eq:synchrotron_fixed_pitch}
\end{equation}
where \(\sigma_T\) is the Thomson cross section and \(m_e\) is the electron mass
\citep{Blumenthal1970, RybickiLightman1979}.
An isotropic pitch-angle average instead gives
\(\langle P_{\rm syn}\rangle=\sigma_TcB^2\gamma^2/(6\pi)\),
where \(B\) is the total local field strength.
Inverse-Compton losses are evaluated using the Klein--Nishina-corrected parameterization of \citet{Fang2021}.
We adopt the same cosmic microwave background and five gray-body target radiation components used in that work.

\begingroup
Synchrotron and IC photons from ultrarelativistic electrons are beamed about the instantaneous electron velocity \citep{RybickiLightman1979,Blumenthal1970,YangZhang2018}.
In the collinear approximation we assign each band's photon rate to this direction and reconstruct the directional emissivity with a normalized angular kernel,
\begin{equation}
K_\kappa(u)=\frac{\kappa e^{\kappa(u-1)}}{2\pi(1-e^{-2\kappa})},
\qquad u=\hat{\boldsymbol v}\cdot\hat{\boldsymbol n},\quad \kappa=\sigma^{-2}.
\end{equation}
Here \(\hat{\boldsymbol n}\) points toward the observer, \(\hat{\boldsymbol v}\)
is the velocity direction, and \(\sigma\) is the numerical angular width in
radians. The width regularizes the sampling of electron directions. We
evaluate the synchrotron spectrum using the instantaneous \(B_\perp\) and
integrate both spectra in photon number across each band.
\par\endgroup

The adopted target components are treated as isotropic photon fields
specified by their temperatures and energy densities.

\begingroup
We integrate the full Klein--Nishina emissivity \citep{Blumenthal1970}.
An isotropic target field and locally isotropic electron directions give isotropic IC
emission \citep{ZdziarskiPjanka2013}. The same electrons in an ordered field
can have a direction-dependent synchrotron emissivity \citep{RybickiLightman1979}.
Spatially anisotropic transport alone does not determine the local velocity distribution.
In the matched control, we replace the IC angular kernel by $1/(4\pi)$ while holding the IC spectrum, X-ray emissivity and trajectories fixed.
\par\endgroup

\subsection{Projected Emissivity Maps and Field Realizations}
\label{subsec:maps}

\begingroup
We use a reference field realization to illustrate the origin of the displaced brightness and two additional realizations to compare peak counts. All three use the field construction and physical parameters of Section~\ref{subsec:transport}. For the peak-count comparison we use the same injection spectrum and age sampling, with 16384 trajectories per field.
\par\endgroup

We consider three orthogonal viewing directions,
denoted \(\mathrm{px}\),
\(\mathrm{py}\),
and \(\mathrm{pz}\),
along the \(+x\),
\(+y\),
and \(+z\) axes,
respectively.
With the regular magnetic field directed along the \(x\) axis,
the \(\mathrm{px}\) line of sight is parallel to the regular field,
whereas the \(\mathrm{py}\) and \(\mathrm{pz}\) lines of sight are perpendicular to it.

\begingroup
We construct intrinsic maps at a common emission time by averaging the directional photon rates over the ages represented by constant injection, with each trajectory weighted according to the injection spectrum (Appendix~\ref{app:numerical_parameters}).
We project the emission onto 2 pc pixels and smooth both bands with the same Gaussian.
These equal-emission-time maps omit light-travel delays along the sightline.
\par\endgroup

Each projected map covers a
\(600~\mathrm{pc}\times600~\mathrm{pc}\)
region centered on the electron injection position.

\subsection{Morphology Measures}
\label{subsec:morphology}

\begingroup
We compare the positions of the brightest peaks and the full-map brightness centroids, and count the identified peaks in each band.
\par\endgroup

For each band \(b\in\{\mathrm{X},\mathrm{TeV}\}\),
the global centroid is

\begin{equation}
\overline{\boldsymbol{R}}_b
=
\frac{
\sum_p I_{b,p}\boldsymbol{R}_p
}{
\sum_p I_{b,p}
},
\label{eq:centroid}
\end{equation}

where \(I_{b,p}\) is the projected emissivity in pixel \(p\)
and \(\boldsymbol{R}_p\) is the corresponding projected position.

The separations between the brightest peaks
and between the global centroids are defined as

\begin{equation}
\Delta_{\rm pk}
=
\left|
\boldsymbol{R}_{\mathrm{X},\rm pk}
-
\boldsymbol{R}_{\mathrm{TeV},\rm pk}
\right|,
\qquad
\Delta_{\rm cen}
=
\left|
\overline{\boldsymbol{R}}_{\mathrm{X}}
-
\overline{\boldsymbol{R}}_{\mathrm{TeV}}
\right|.
\label{eq:offsets}
\end{equation}

\begingroup
For both peaks and centroids we report the individual displacements from the present pulsar as well as the distance between bands. The latter is the magnitude of the difference of the two displacement vectors.
\par\endgroup

\begingroup
We apply the same peak-identification rule (Appendix~\ref{app:numerical_parameters}) to both bands in each view. The three projections of a given field are correlated.

For a fixed aperture \(\mathcal A\), the fraction of the band brightness it encloses is
\(f_{b,\mathcal A}=\sum_{p\in\mathcal F}a_{p,\mathcal A}I_{b,p}/\sum_{p\in\mathcal F}I_{b,p}\),
where \(\mathcal F\) is the full analysis field and \(a_{p,\mathcal A}\) is the fraction of pixel \(p\) inside the aperture.
\par\endgroup

\section{Results}
\label{sec:results}

\subsection{Brightest X-Ray and TeV Regions and Global Centroids}
\label{subsec:results_offsets}

\begin{figure*}[t]
\centering
\includegraphics[width=0.85\textwidth]{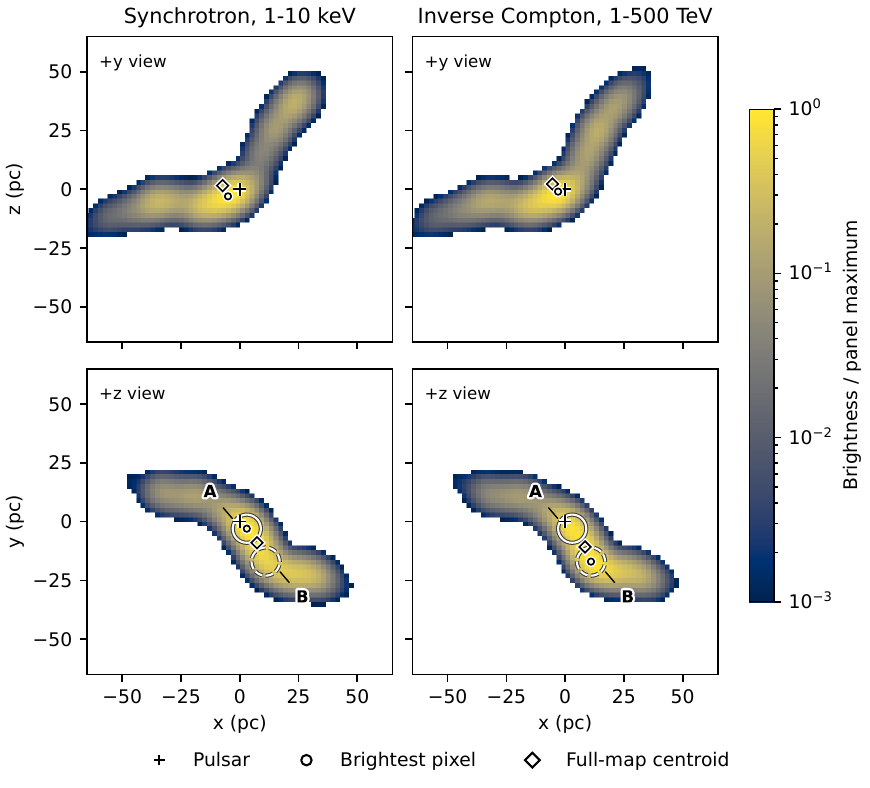}
\caption{Intrinsic X-ray and TeV brightness in the reference field after 300 yr of
hemispheric injection. Rows show two sightlines for the same 32768
trajectories. Each map is scaled to its own maximum and displayed above
$10^{-3}$ of that maximum. Symbols mark the pulsar, brightest pixel and
full-map centroid. The solid and dashed circles in the lower panels
mark the same two 6 pc apertures in both bands. All maps use a
$10^\circ$ directional kernel, 2 pc pixels and 3.44 pc Gaussian
spatial smoothing. The panels show $\pm65$ pc. Fractions are measured
over the full analysis field.}
\label{fig:directional_examples}
\end{figure*}

\begingroup
In the reference field the X-ray and TeV maxima can lie far apart even when the full-map centroids are close (Figure~\ref{fig:directional_examples}).
Along \(+z\), the X-ray and TeV maxima lie 4.24 and 20.25 pc from the pulsar, respectively.
The peaks are 16.12 pc apart, while the full-map centroids differ by only 2.10 pc.
Along \(+y\), the peak and centroid separations are 2.83 and 2.01 pc, respectively.
For these two sightlines, changing the viewing direction affects the peak separation much more strongly than the centroid separation.
\par\endgroup

\subsection{Physical Origin of the Displaced Brightness}
\label{subsec:results_mechanism}

\begingroup
Regions illuminated by a single electron population can differ in their relative X-ray and TeV brightness. Both bands select electrons moving toward the observer. In the weak fields considered here, keV synchrotron emission favors the high-energy end of the electron distribution and depends on the instantaneous transverse field \(B_\perp\). TeV inverse-Compton emission weights the electron energies according to the scattering spectrum of the target photons.

We centered two nonoverlapping apertures on the maxima of the $+z$
maps, A at $(3,-3)$ pc and B at $(11,-17)$ pc (Figure~\ref{fig:directional_examples}).
At 6 pc radius, A and B contain respectively
25.1\% and 15.7\% of the X-ray weight, and 20.1\% and 24.0\% of the
TeV weight. Thus A is brighter in X-rays and B in TeV emission even
when integrating over finite areas. The same ordering holds at 4 pc.

Holding the saved particle energies, directions, positions and cooling
histories fixed, we evaluated the synchrotron photon rate with the
same $B_\perp=1\,\mu{\rm G}$ at every position. The 6 pc X-ray A/B ratio
changes from 1.60 to 0.76. Independently, replacing the IC direction
kernel by $1/(4\pi)$ changes the TeV A/B ratio from 0.84 to 1.34.
At fixed particle histories, the local field weighting of synchrotron emission and the directional selection of IC emission can thus each reverse which region is brighter in its band.

Electrons with ages below 150 yr favor aperture A in both bands, whereas those aged 150--300 yr favor B.
Combining the two intervals, the younger electrons supply the net X-ray excess in A and the older electrons supply the net TeV excess in B.
\par\endgroup

\subsection{Multiple Peaks and Source Association}
\label{subsec:results_multipeak}

\begingroup
A single pulsar can produce unequal numbers of bright regions in the two bands. In the first additional field realization, all three views have two X-ray peaks and one TeV peak. In the second, the $+y$ view has one X-ray peak and two TeV peaks. Along the same sightline, the two bands weight the electron spectrum differently, and the local transverse field further modulates the X-ray brightness. These differences can bring a local maximum above the peak threshold in one band while it falls below the threshold in the other.

The nearest TeV peak to a pulsar or an X-ray peak can therefore be one of several bright regions powered by the same accelerator. In the $+z$ view of the reference field, the nine tested injection spectra preserve the interband peak separation and the two TeV peaks, while the centroid separation and the number of X-ray peaks vary (Appendix~\ref{app:sensitivity}).
\par\endgroup

\section{Discussion}
\label{sec:discussion}

\subsection{Magnetic-mirage Interpretation}
\label{subsec:mirage_interpretation}

\begingroup
The X-ray--TeV displacement arises because the two bands emphasize different parts
of the same transported electron distribution.
In the low-field regime considered here, the X-ray emissivity favors high-energy electrons and depends on the local transverse field. A change in the relative brightness of two extended regions can shift the maximum from one to the other. Emission surrounding both regions still contributes to each centroid, so the centroids can remain nearby even when the brightest peaks are well separated, as in Figure~\ref{fig:directional_examples}. Peaks without a close counterpart in the other band can thus trace a common accelerator.

Earlier magnetic-mirage calculations linked X-ray structure to the orientation of the field \citep{Bao2025PRL}.
In the expanding flux tube modeled by \citet{Sun2026FluxTubes}, magnetic focusing and the viewing direction help select the visible X-ray tail, and the TeV emission peaks near a diffusion zone at the tube exit. In the steady-state model of \citet{Roy2026Displaced}, a narrow beam travels before scattering into a transverse sightline. A distinct displaced peak develops when the emitting electrons scatter and cool on comparable timescales. Here the initial directions fill a hemisphere, and the synchrotron and IC weights select different regions of a three-dimensional turbulent field.
\par\endgroup

\begingroup
The viewing geometry also affects anisotropic-diffusion interpretations of Geminga \citep{Liu2019Geminga}. In a coherent field, reproducing the apparent symmetry of a halo restricts the allowed sightlines \citep{DeLaTorreLuque2022}. Sampling several magnetic coherence lengths can modify this constraint \citep{YanWuLiu2025}. A transition from quasi-ballistic to diffusive transport or enhanced turbulence in the parent remnant can also shape a TeV halo \citep{Recchia2021Ballistic,Fang2019SlowDiffusion,AmatoRecchia2024}.
\par\endgroup

\subsection{Magnetic-field Dependence of X-Ray Visibility}
\label{subsec:xray_visibility}

\begingroup
The transverse field in Equation~\ref{eq:synchrotron_fixed_pitch} sets both the electron energy required to emit in the X-ray band and the synchrotron cooling time \citep{RybickiLightman1979}. For an ultrarelativistic electron, the critical photon energy is
\par\endgroup

\begin{equation}
E_{\rm syn}
\simeq
6.6~{\rm keV}
\left(
\frac{B_\perp}{10~\mu{\rm G}}
\right)
\left(
\frac{E_e}{100~{\rm TeV}}
\right)^2 ,
\label{eq:esyn_visibility}
\end{equation}

and the synchrotron-only cooling time is

\begin{equation}
t_{\rm syn}
=\frac{4\pi m_ec}{\sigma_T B_\perp^2\gamma}
\simeq
8.35\times10^2~{\rm yr}
\left(
\frac{E_e}{100~{\rm TeV}}
\right)^{-1}
\left(
\frac{B_\perp}{10~\mu{\rm G}}
\right)^{-2}.
\label{eq:tsyn_visibility}
\end{equation}

The total cooling time is shorter when inverse-Compton losses are important,
with the inverse-Compton contribution modified at high energies by Klein--Nishina suppression
\citep{Blumenthal1970, Fang2021}.

\begingroup
A stronger \(B_\perp\) increases the synchrotron power at fixed electron energy, lowers the energy needed to radiate in a given band, and shortens the cooling time. At \(B_\perp=1~\mu{\rm G}\), the critical photon energies 1--10 keV correspond to electron energies of about 123--388 TeV.
\par\endgroup
\begingroup
For the inner Geminga halo, \citet{Liu2019XrayGeminga} inferred \(B\lesssim1~\mu{\rm G}\) from XMM-Newton and Chandra limits under an isotropic-diffusion model. XMM-Newton and NuSTAR observations covering a broader energy range and larger angular scales further constrain the field, diffusion coefficient and high-energy electron spectrum \citep{GemingaXray2024}.

In an evolved halo with injection sustained over the relevant cooling times, electrons released earlier can cool below the energies required for keV synchrotron emission and still produce lower-energy IC photons. The X-ray signal preferentially samples recent releases and can be more compact than the TeV halo \citep{Li2022EROSITA,GemingaXray2024}.
\par\endgroup

\subsection{Observational Tests}
\label{subsec:observational_tests}

\begingroup
A common electron population can be tested by tracing how the peaks, centroids and extended profiles change with photon energy. For a source at distance \(D\), a projected separation \(\Delta R\) subtends an angle \(\Delta\theta\simeq\Delta R/D\). In X-rays, the comparison requires separating compact PWN and point-source emission from the diffuse component \citep{Weisskopf2002Chandra, Posselt2017Geminga, Khokhriakova2024EROSITA, Wu2024XrayTransport}. Spatially resolved TeV spectra from the Cherenkov Telescope Array Observatory could test how the spectrum varies between the bright regions \citep{Eckner2023CTAhalos}.

In the reference field, the two fixed regions exchange brightness rank with IC photon energy, and the low-energy GeV centroids remain displaced from the pulsar (Appendix~\ref{app:gev_observability}). With sustained injection, pitch-angle scattering can reduce the contrast of a spot produced by directed escape if it redistributes the lower-energy electrons' directions before they cool or escape \citep{Roy2026Displaced}. The spatial density can remain asymmetric along the field. Measuring a GeV displacement requires localizing the extended component. For the synthetic halo placed in the field of PSR J1740+1000 (J1740) and normalized at 30 TeV, the expected Fermi Large Area Telescope (LAT) counts are too low to locate its centroid.

Spatially resolved X-ray polarization could constrain the projected field geometry across the bright regions. Beaming selects the electron velocities, so even a bright X-ray region can contain fields inclined to the sightline (Appendix~\ref{app:sensitivity}). The observed polarization fraction depends on how the contributions to Stokes \(Q\) and \(U\) add or cancel relative to the total intensity \(I\) along the sightline and across the aperture.

A coherent energy-dependent pattern of X-ray,
GeV,
and TeV offsets and extended structures
would provide a stronger test of a common transported electron population
than positional coincidence in any single band.
\par\endgroup

\subsection{Model Scope}
\label{subsec:limitations}

\begingroup
The 300 yr release interval isolates the contribution of recently injected electrons. The prescribed field omits their feedback on the turbulence. In an evolved halo, proper motion can separate older and younger release sites, and a bow shock or magnetotail can direct escape along the downstream flow (Appendix~\ref{app:sensitivity}). Interaction with the parent remnant can introduce further asymmetries \citep{VanDerSwaluw2001,Blondin2001,Gelfand2009PWN,Kolb2017CompositePWN}. Waves excited by escaping particles could modify the scattering rate and hence the location of bright regions \citep{Evoli2018SelfConfinement,Mukhopadhyay2022SelfGenerated,Krumholz2024Terzan5}. Comparison with an individual source also requires its distance, X-ray absorption and the instrumental response. The three field realizations and their correlated views illustrate possible morphologies. Estimating their Galactic incidence would require the distributions of pulsar ages, release histories and environments.
\par\endgroup

\section{Conclusions}
\label{sec:conclusions}

\begingroup
Radiative weighting and viewing geometry can make different parts of one pulsar-injected electron population dominate the X-ray and TeV emission. In the illustrated $+z$ view the peaks are about 16 pc apart, while the full-map centroids differ by about 2 pc. Integrating the emission over equal apertures around the two peaks shows that one region is brighter in X-rays and the other at TeV energies.

Either band can contain more bright peaks than the other. For the finite release episode modeled here, a single accelerator can therefore produce several bright regions whose positions and numbers differ across bands. Comparing the extended emission and its centroid alongside the individual peaks gives a fuller basis for associating those regions with a pulsar.
\par\endgroup

\begin{acknowledgments}
The authors thank Jason Evans for helpful discussions.
This work is supported by the NSFC grants under Nos. 12393852, 12605186, 12121003, and 12573047.
\end{acknowledgments}

\appendix

\section{Numerical Setup and Morphology Measures}
\label{app:numerical_parameters}

\begingroup
The reference realization and the two additional realizations, in the order discussed in Section~\ref{subsec:results_multipeak}, have simulation identifiers R777, R1 and R13, respectively. Each of the four field levels uses a periodic $256^3$ grid. From the finest to the coarsest level, the grid spacings are $(8\times10^{-8},4\times10^{-6},2\times10^{-4},10^{-2})$ kpc and the relative rms amplitudes are $(0.0193,0.0711,0.2616,0.9624)$. We use $600\times600$ pc maps with 2 pc pixels and Gaussian smoothing of standard deviation 3.44 pc in both bands.

We draw one initial electron energy per equal logarithmic stratum within each segment. The X-ray--TeV segments span 17.57--400 and 400--10000 TeV. Each segment receives its share of the total injected energy according to $\int E_0^{1-\alpha}\exp(-E_0/E_{\rm cut})\,dE_0$. For the GeV calculation we add a 0.01--17.57 TeV segment and use 8192 trajectories per segment. For constant injection over $T=300$ yr, trajectory $i$ is sampled at ages $\tau_{ki}=(k+u_i)T/K$, where $K=1024$, $k=0,\ldots,K-1$, and $u_i$ is uniform on $[0,1)$ and shared by all nodes on that trajectory. Each node has weight $1/K$. The IC target temperatures are $(2.725,33.1,313.3,3249.3,6150.4,23209)$ K, with respective energy densities $(0.26,0.25,0.055,0.37,0.23,0.12)$ eV cm$^{-3}$.

For peak identification we set nonfinite and negative pixel values to zero. Let $I$ be the resulting smoothed map, $I_{\max}$ its maximum, $m$ its median, and $\sigma_{\rm MAD}=1.4826\,\operatorname{median}|I-m|$. We select $3\times3$ local maxima at or above
\begin{equation}
 I_{\rm thr}=\max(0.15\,I_{\max},\,m+8\sigma_{\rm MAD}).
 \label{eq:appendix_intensity_threshold}
\end{equation}
Adjacent maximum pixels on a plateau count as one candidate. In descending order of brightness, we retain a candidate at least 10 pc from every previously accepted peak, up to eight peaks per map. The centroid in Equation~\ref{eq:centroid} uses the full map.
\par\endgroup

\section{Sensitivity Checks}
\label{app:sensitivity}

\begin{figure*}[htbp]
\centering
\includegraphics[width=0.94\textwidth]{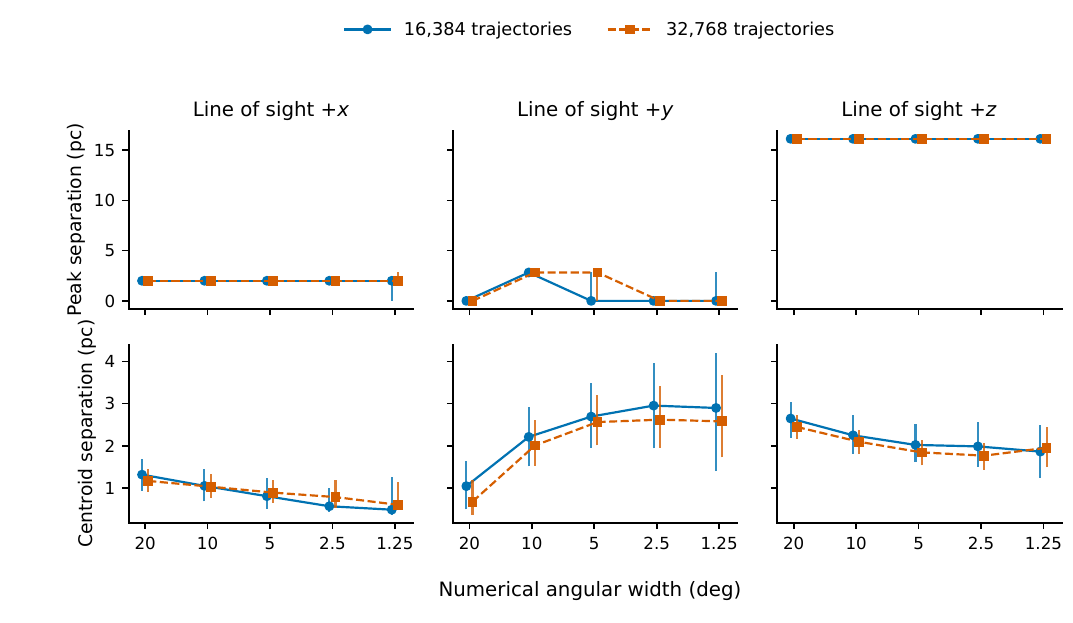}
\caption{Interband peak separations (top) and full-map centroid separations (bottom) versus numerical angular width. Columns show the three sightlines through the reference field. Solid lines with circles denote 16384 trajectories and dashed lines with squares denote 32768. Points at each angular width are offset slightly for legibility. Bars span the 2.5th--97.5th percentiles of 200 whole-trajectory bootstrap samples, conditional on this field and its recorded histories. The resampling uses 16 energy groups, coarser than the original injection strata.}
\label{fig:nwidth}
\end{figure*}

\begingroup
Figure~\ref{fig:nwidth} compares the peak and centroid separations at five angular widths in the reference field. Along $+z$, both trajectory samples give a peak separation of 16.12 pc at every width. At $10^\circ$ the centroid separation is 2.25 pc for the 16384 trajectories used in the three-field comparison and 2.10 pc for the 32768 trajectories in Figure~\ref{fig:directional_examples}. Along $+y$ at $5^\circ$, increasing the sample changes the peak separation from 0 to 2.83 pc.
\par\endgroup

\begingroup
For the 32768 trajectories in Figure~\ref{fig:directional_examples}, we hold the particle histories, X-ray map and IC spectrum fixed and replace only the $10^\circ$ directional IC kernel by $1/(4\pi)$. Table~\ref{tab:ic_angular} gives the resulting interband distances.
\par\endgroup

\begin{table}[htbp]
\centering
\caption{X-ray--TeV separations (pc) under two IC angular prescriptions.}
\label{tab:ic_angular}
\begin{tabular}{c@{\quad}cc@{\qquad}cc}
\hline
 & \multicolumn{2}{c}{Brightest peaks} & \multicolumn{2}{c}{Full-map centroids} \\
Sightline & Directional & Angle-averaged & Directional & Angle-averaged \\
\hline
$+y$ & 2.83 & 7.21 & 2.01 & 11.44 \\
$+z$ & 16.12 & 2.83 & 2.10 & 6.91 \\
\hline
\end{tabular}
\end{table}

\begingroup
Angular averaging brings the $+z$ peaks closer together while increasing the centroid separation along both sightlines. The viewing selection also permits strongly inclined magnetic fields to dominate a bright X-ray pixel. Across the three views at $5^\circ$ and $10^\circ$, the intensity-weighted median acute field--sightline angle in the brightest smoothed X-ray pixel ranges from $58.1^\circ$ to $61.9^\circ$. Fields within $30^\circ$ of the sightline supply at most $2.6\times10^{-6}$ of the intensity in these pixels.

For the reference field along $+z$ at $10^\circ$, we reweighted the 16384-trajectory sample at fixed total injected energy over 17.57--10000 TeV. The nine combinations of $\alpha=1.5,2.0,2.5$ and $E_{\rm cut}=100,300,1000$ TeV all give a 16.12 pc peak separation and two TeV peaks. The centroid separations span 2.04--3.85 pc and the X-ray peak count ranges from one to two.

A separate matched comparison uses 32768 trajectories per energy segment and one random age per trajectory. Along $+z$ at $10^\circ$, its stationary hemispheric-injection reference gives a peak separation of 18.87 pc. Moving the source at the measured transverse speed of 329 km s$^{-1}$ \citep{Yao2026J1740Timing}, with zero radial speed, gives 16.12 pc. Doubling both magnetic amplitudes also gives 16.12 pc, while isotropic injection gives 2.83 pc. At $5^\circ$ the stationary and moving cases give 4.47 and 16.12 pc, respectively. The source travels only 0.10 pc in 300 yr, limiting the proper-motion comparison to recent releases.
\par\endgroup

\section{GeV Morphology and LAT Sensitivity}
\label{app:gev_observability}

\begin{figure*}[htbp]
\centering
\includegraphics[width=0.93\textwidth]{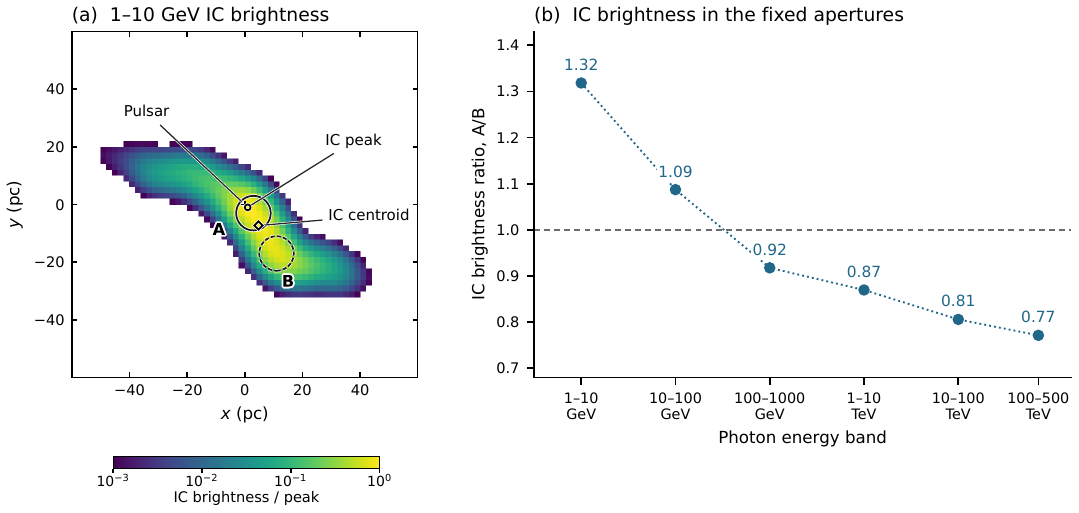}
\caption{GeV morphology and energy dependence of the fixed-aperture IC brightness ratio for the $+z$ sightline at $10^\circ$ angular width. Left, the 1--10 GeV map is scaled to its maximum and displayed down to $10^{-3}$ of that value. The plus, open circle and diamond mark the pulsar, IC maximum and full-map IC centroid. The solid and dashed circles mark the 6 pc apertures at the X-ray (A) and broad-band TeV (B) maxima of Figure~\ref{fig:directional_examples}. Right, each point gives the ratio of aperture weights integrated over the indicated photon band, plotted at its geometric mean energy. The horizontal line marks equal brightness.}
\label{fig:gev_ratio}
\end{figure*}

\begingroup
We extend the reference injection spectrum ($\alpha=2$, $E_{\rm cut}=1$ PeV) down to 0.01 TeV over the same 300 yr interval. Along $+z$ the 1--10 GeV maximum lies 2.83 pc from the X-ray maximum. In the two 6 pc apertures of Figure~\ref{fig:directional_examples}, the IC brightness ratio A/B decreases from 1.32 at 1--10 GeV to 0.77 at 100--500 TeV, crossing unity between the 10--100 and 100--1000 GeV bands (Figure~\ref{fig:gev_ratio}). The two lowest-energy centroids remain 8.73 and 10.64 pc from the pulsar. The radii enclosing 68\% of the brightness about the centroids are comparable in the lowest and highest bands (13.35 and 14.94 pc).

We placed this synthetic template in the J1740 field at 1.22 kpc ($+x$ east, $+y$ north) and normalized it to the 30 TeV flux of \citet{Cao2025J1740}. Folding the IC emission through the Fermi-LAT exposure, point-spread function and energy dispersion gives 0.73 expected halo photons in the 10--500 GeV Pass~8 SOURCE data (MET 239557417--737683205, $14^\circ\times14^\circ$ region). The sky model includes the catalog pulsar, neighboring sources and diffuse emission. At this flux the expected counts give little information on the template's intrinsic $0.52^\circ$ centroid displacement. The 30 TeV normalization fixes only the amplitude. The template exceeds the published central spectrum by a factor of eight at 200 TeV and places the TeV centroid farther from the pulsar than the LHAASO fit \citep{Cao2025J1740}. The count estimate thus describes LAT sensitivity to this template in the J1740 field.
\par\endgroup

\end{document}